\documentclass[a4paper,11pt]{article}
\usepackage{graphicx}
\usepackage{pos}
\usepackage{comment}

\usepackage{amsmath,tikz}
\usetikzlibrary{arrows.meta,decorations.markings,decorations.pathmorphing}
\DeclareMathOperator{\sech}{sech}

\title{Decoherence and effective dynamics in Axion Domain Wall Networks}

\author*[a,\dagger]{Amedeo M. Favitta}
\affiliation[a]{ INFN, Laboratori Nazionali del Sud,\\ 
Via S. Sofia 62, I-95123 Catania, Italy}

\note[\ensuremath{\dagger}]{Present address: The author is currently an independent researcher based in Palermo, Italy. The research presented here began while
the author was affiliated with the University of Palermo and INFN,
Laboratori Nazionali del Sud.}

\emailAdd{amedeomaria.favitta@unipa.it}
\emailAdd{amedeo.fav@gmail.com}

\abstract{
We use the Schwinger-Keldysh formalism to describe the
reduced dynamics of axion domain walls.
For a planar wall moving through the primordial plasma, we evaluate thermal friction at finite velocity and temperature, recover the pressure from free photon scattering on the wall already discussed in the literature, and include plasma effects from one-loop lepton polarization.
We use a Velocity-dependent One-Scale model to estimate the minimum vacuum-energy splitting from the bias potential required for the wall network to collapse before domination, while remaining compatible with Big Bang Nucleosynthesis bounds on the primordial abundances of the light elements. We work with heavy photophilic axion-like particles in the mass range $0.1 \, \rm GeV \lesssim m_\phi \lesssim 30 \,\rm GeV$ with coupling constants $10^{-9} \, \rm GeV^{-1}\lesssim |g_{\phi \gamma \gamma}| \lesssim 10^{-3}\,  \rm GeV^{-1}$, whose effective potential is generated by a dark \(SU(3)\) sector. Assuming fast wall conversion to free axions followed by their decay into photons, we find that including thermal friction in the Velocity-dependent One-Scale model changes the minimum splittings of the vacuum energy. 
Furthermore, thermal friction can strongly suppress the wall root-mean-square velocity during the early stages of the evolution.

We also derive, using similar methods, the leading effect of the wall curvature on sourcing bulk axion fluctuations for a prescribed wall configuration. We apply this to a simple toy model in a fixed four-dimensional de Sitter spacetime and derive the corresponding influence action. The same influence
action can describe decoherence: the plasma noise kernel, related to the retarded Green's function through the fluctuation-dissipation theorem, suppresses
superpositions of wall configurations, while the same axion continuum modes can act
as a decohering environment when the wall dynamics excites them, as can happen during the collapse of a wall.
}

\FullConference{
4th General Meeting of COST Action COSMIC WISPers (CA21106)\\
22--25 June 2026\\
Corfu, Greece
}

\begin{document}
\maketitle

\section{Introduction}\label{sec:intro}
Axions are well-motivated dark matter
candidates that can arise from the spontaneous breaking of approximate
global \(U(1)\) symmetries \cite{HiramatsuKawasakiSaikawa2010,BlasiMariotti,Favitta:2025neq}. The Peccei-Quinn symmetry associated
with the QCD axion is a prominent example.
If such a symmetry is broken after inflation, a network of
axion cosmic strings is expected to form.
When the axion potential becomes dynamically relevant, domain walls can form
and attach to the strings. For a domain wall number \(N_{\rm DW}=1\), the string-wall network
is unstable and collapses, while a network with \(N_{\rm DW}>1\) and no bias between the
vacua of the potential can survive and eventually dominate the cosmic energy
density~\cite{HiramatsuKawasakiSaikawa2010}.

We study in Sec.~\ref{sec:model} the local dynamics of an isolated domain wall coupled to an environment 
which can be the primordial plasma or the same fluctuations of the axion field.
In both cases, the causal response is governed by a retarded
correlator in the perturbative limit.

In Sec.~\ref{sec:friction} we consider a photophilic ALP whose potential is generated by a dark \(SU(3)\) sector, and we study how the thermal friction acting on its walls changes the bias potential required to annihilate the wall network before domination \cite{BlasiMariotti}. We do this by numerically integrating the corresponding Velocity-dependent One-Scale (VOS) equations from a temperature near the dark confinement temperature 
and compare the estimated time for a network collapse due to the bias potential with the time at which the density of a surviving network reaches the radiation density.

We extend the low-frequency approximation of Ref.~\cite{hassan2025chern} for evaluating the thermal pressure acting on a planar wall
and include plasma effects from leptons, accounting for their contributions to the retarded photon self-energy.

The same formalism with an influence action also shows how the curvature of a wall can source bulk axion fluctuations, as in Sec.~\ref{sec:collapse}.
We show this with a toy model on a fixed four-dimensional de Sitter ($dS_4$) spacetime. This provides a starting
point for future calculations of the emitted spectrum in more realistic and interesting scenarios. The full treatment and derivations are given in Ref.~\cite{Favitta:WallSupplement}.

\section{Effective dynamics of the axion domain wall}
\label{sec:model}
We will consider for simplicity a real axion field $\phi$ with a sine-Gordon potential
\begin{equation}
S_\phi[\phi]
=
\int d^{4}x\,
\Bigg[
\frac{1}{2}(\partial_\mu \phi)(\partial^\mu \phi)
-m_\phi^2 f_\phi^2\bigg[1-\cos{\Big(\phi/f_\phi\Big)}\bigg]-V_{\mathrm{bias}}(\phi)\Bigg],
\qquad \phi\equiv\phi+2\pi N_{\mathrm{DW}}f_\phi,
\label{eq:Sphi}
\end{equation}
where $m_\phi$ is the axion mass, $f_\phi$ its decay constant and \(V_{\mathrm{bias}}(\phi)\) is a small bias potential that lifts the degeneracy of the sine–Gordon vacua and can be of quantum gravity origin \cite{BlasiMariotti,Favitta:2025neq}. We denote the resulting vacuum-energy splitting by \(\Delta V\). We will mainly assume  \(V_{\mathrm{bias}}(\phi)=0\), but we will consider it when studying its joint effect with thermal friction on the evolution of the wall networks.
It has a planar kink solution moving with velocity $v$ in the direction x
\begin{equation}
   \phi_K(\rho)=f_\phi \Big[2 \pi k+4\arctan e^{m_\phi\rho} \Big],\qquad k=0,\ldots,N_{\rm DW}-1,
  \label{eq:kink}
\end{equation}
where $\sigma_{\rm w}=\int d\rho\, (\phi_K')^2=8m_\phi f_\phi^2 $ is the rest tension of the wall and $\rho= \gamma (x-vt)$ is, in this case, the proper distance normal to the wall with a Lorentz factor $\gamma=(1-v^2)^{-1/2}$. 
The dynamics of a wall can
be described in terms of an effective action for the
worldsheet $X^\mu(\xi)$ with leading term
\begin{equation}
  S_{\rm NG}=-\sigma_{\rm w}\int d^3\xi\,\sqrt{|h|},
  \label{eq:ng}
\end{equation}
which is the Nambu-Goto action with the induced metric $h_{ab}=g_{\mu\nu}(X)\partial_aX^\mu\partial_bX^\nu$ and \(h=\det h_{ab}\).
The derivative expansion and further leading-order terms are controlled by the ratio between the wall
thickness $(\gamma m_\phi)^{-1}$ and the local curvature terms as discussed in Ref.~\cite{effectivePhysRevD.111.056007}.

We use the Schwinger-Keldysh formalism to describe the reduced
dynamics as discussed in detail in Refs.~\cite{Favitta:2025neq,Favitta:WallSupplement}. 
If we have an interaction Lagrangian of the form $ \mathcal L_{\rm int}= g B(x) \phi(x)$ , with an environmental field $B(x)$ with $\langle B(x) \rangle_B=0$,  
the influence action to order $g^2$ is
\begin{equation}
  \begin{aligned}
    S_{\rm IF}^{(2)}
      &= g^2 \int d^4 x \int d^4 x' \Big[ \phi_q(x) G_R(x,x') \phi_c(x')+\frac{i}{2}\phi_q(x) N(x,x') \phi_q(x') \Big] ,
  \end{aligned}
  \label{eq:influence}
\end{equation}
where  $G_R(x,y) =i\theta(x^0-y^0)\langle[B(x),B(y)]\rangle_B $ is the retarded Green's function. The Hadamard Green's function is $N(x,y)=\tfrac12\langle\{B(x),B(y)\}\rangle_B$ , and we have written the system field $\phi$ in the Keldysh basis \(\phi_c=\frac{1}{2}(\phi_++\phi_-)\) and $\phi_q=\phi^+-\phi^-$. The retarded kernel governs the dissipative and reactive responses, while the noise kernel suppresses interference between different possible field histories, so it is associated with decoherence.

\section{Application to thermal friction on axion domain walls}\label{sec:friction}

We consider a photophilic ALP field coupled to the electromagnetic field through the
Chern-Simons interaction $\mathcal L_{\rm int}=g_{\phi \gamma\gamma}\,
\phi(x)\, \mathcal{O}(x)= g_{\phi \gamma\gamma}\,
\phi(x)\, \mathbf E(x)\cdot\mathbf B(x)$. 

We consider a
planar wall moving with velocity $v$ inside the primordial plasma, which then feels thermal friction. From the energy-momentum balance and using Eq.~\eqref{eq:influence}, we obtain the force per unit area applied on the wall, as derived in detail in Ref.~\cite{Favitta:WallSupplement}
\begin{equation}
  P_{\gamma}
   =4\pi f_\phi^2 g_{\phi\gamma\gamma}^2 \int_0^\infty\frac{dk}{k}\,
     \sech^2\!\left(\frac{\pi k}{2\gamma m_\phi}\right)
     \operatorname{Im}G^R_{\mathcal O}(vk,k),
  \label{eq:pressure}
\end{equation}
where $G^R_{\mathcal O}(\omega,k)$ is the Fourier transform of the retarded Green's function of the operator $\mathcal{O}(x)$. In the free-photon limit, this agrees with a direct calculation
using the Born reflection coefficient performed in Refs.~\cite{FAVITTA2023169396,BlasiMariotti}. This expression also improves the analogous one in Ref.~\cite{hassan2025chern}.

We take care of the plasma effects by evaluating the convolution of two dressed
photon contributions. Using the 4-vectors $Q=K-P$ and $K$ with the vertex
$V_{\mu\nu}=\epsilon_{\alpha\mu\beta\nu}P^\alpha Q^\beta$, we obtain from the complete treatment in Ref.~\cite{Favitta:WallSupplement}
\begin{equation}
 \operatorname{Im}G^R_{\rm \vec E \vec B}(K)
  =\frac14\int\frac{d^4P}{(2\pi)^4}\,
     V_{\mu\nu}V_{\alpha\beta}\rho^{\mu\alpha}(P)\rho^{\nu\beta}(Q)
     [1+n_B(P^0)+n_B(Q^0)] .
 \label{eq:bubble}
\end{equation}
where  $\rho(P)=-2\operatorname{Im}D^R(P)$ is the photon spectral density
and $n_B(E)=(e^{\beta E}-1)^{-1}$. We include the real and absorptive one-loop lepton polarizations in the dressed propagators. We report the complete calculations of the retarded photon self-energy and the dressed photon bubble, along with the Feynman diagrams and a discussion on the connected fermion boxes, in Ref.~\cite{Favitta:WallSupplement}.

\begin{figure}[!t]
  \centering
  \includegraphics[width=\linewidth]{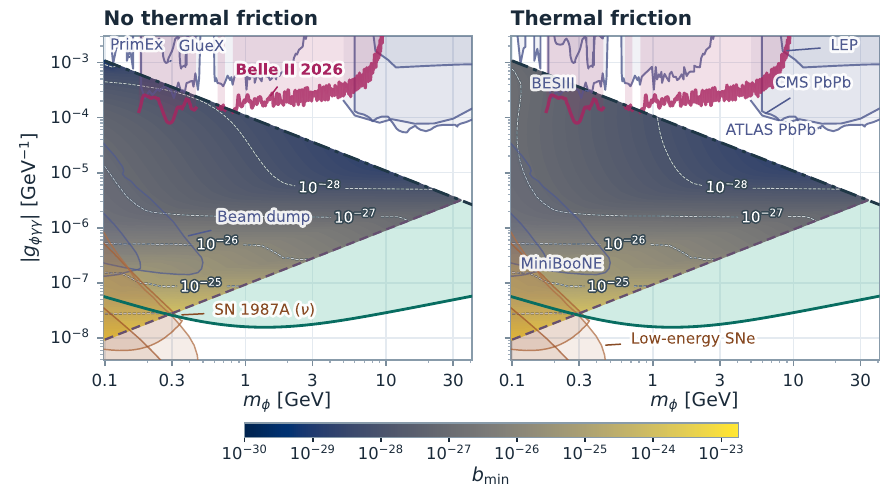}
  \caption{Plot in the parameter space with the dimensionless bias $b_{\rm min}=\Delta V_{\rm min}/(m_\phi^2f_\phi^2)$, where $\Delta V$ is the splitting of the vacuum energy. We require network collapse before wall domination and
within the BBN bounds, assuming a fast conversion of the wall
energy into ALPs followed by decay to photons. We
estimate the collapse temperature $T_\star$ from the equality
$\Delta V=\sigma_{\rm w}/L(T_\star)$ \cite{BlasiMariotti} and start the VOS integration at temperature \(T_i=\sqrt{m_\phi f_\phi}\).
The green band satisfies $\ell_f^{-1}>3H$ at $T=m_\mu$
and $v=0.38$, together with the requirement $f_\phi/T_c\geq3$.
The dash-dotted line corresponds to $f_\phi/T_c=3$, where $T_c$ is the dark
confinement temperature. The dashed line corresponds to our maximal initial temperature \(T_i=158\,\mathrm{GeV}\). We also show the relevant
experimental and astrophysical bounds, whose references are listed in  Sec.~S6 of Ref.~\cite{Favitta:WallSupplement}}
  \label{fig:alp-constraints}
\end{figure}

Our results are summarized in the plot in Fig.~\ref{fig:alp-constraints}, which shows a reference green region in parameter space $(m_\phi,g_{\phi \gamma \gamma})$ where the thermal friction significantly affects the wall dynamics in the VOS model with the friction length $l_f^{-1}=P_\gamma/(\sigma_w \gamma v)$. We also show the minimal values of the axion potential biases for which the wall network collapses before wall domination and does not conflict with BBN bounds on the abundances of light elements. Furthermore, friction significantly affects the rms velocity. We show all details on the imposed bounds and the VOS model in Ref.~\cite{Favitta:WallSupplement}.

\section{Wall curvature sourcing the bulk axion modes}\label{sec:collapse}

Let $\rho$ be the proper distance from the wall.
We write $\phi(x)=\phi_K(\rho)-q(\rho) Y(\xi)+\eta(x)\), where $q(\rho)=\partial_\rho\phi_K(\rho)$, \(Y\) is the normal displacement field and $\eta(x)$ is a field orthogonal to $q(\rho)$.
 We denote by \(P_\perp\)  the projector
onto the continuum eigenfunctions of the operator \(\mathcal H_\perp=-\partial_\rho^2+V''(\phi_K)\) \cite{LuehrmannSchlag2023,Favitta:WallSupplement}, which has the effect that $P_\perp q(\rho)=0$.

We can express the metric in the Gaussian normal coordinates~\cite{Guven1993} as
$\mathrm{d}s^2=h_{ab}\mathrm{d}\xi^a\mathrm{d}\xi^b-\mathrm{d}\rho^2$.
Let $w=\sqrt{|h(\rho)|/|h(0)|}$,
$K_{ab}=\tfrac12\partial_\rho h_{ab}$ and $\mathcal K=K^a{}_a$. We define
\(R_{nn}=R_{\mu\nu}n^\mu n^\nu\) with \(n^\mu n_\mu=-1\).
The planar kink satisfies the equation \(\phi_K''=V'(\phi_K)\), so if we substitute in the classical 
field equation in curved spacetime, we obtain
\begin{equation}\label{cleom}
    w(\rho) [\nabla_\mu\nabla^\mu \phi_K+V'(\phi_K)]=-q(\rho)\,\partial_\rho w(\rho).
\end{equation}
For \(m_\phi \, R_c\gg1\), we can expand around $\rho=0$ and applying the projector \(P_\perp\), 
the right side of Eq.~\eqref{cleom} becomes \cite{Favitta:WallSupplement}
\begin{equation}
 S_\perp(\rho)\equiv P_\perp(-q(\rho)\,\partial_\rho w(\rho))
 =\bigl(K_{ab}K^{ab}+R_{nn}-\mathcal K^2\bigr)_0\,\rho \,q(\rho)
 +O\!\left(m_\phi^2f_\phi(m_\phi \,R_c)^{-3}\right),
 \label{eq:rad-source}
\end{equation}
where \(R_c\) is a characteristic curvature scale, and, for a prescribed worldsheet where we set \(Y=0\), we obtain that
\begin{equation}
 P_\perp w(\rho) \bigl[\nabla_\mu\nabla^\mu+V''(\phi_K)\bigr]P_\perp\eta(x)
 =-S_\perp(x).
\end{equation}
We can therefore write an effective action of the form of Eq.~\eqref{eq:influence} with environment field $B(x)=\eta(x)$ 
and system field $S_\perp(x)$  with an integration over the measure
\(d\mu_0=\sqrt{|h(0)|}\,d^3\xi\,d\rho\). 

If we take a fixed $dS_4$ spacetime with Hubble
parameter $H\ll m_\phi$, an induced metric, obtained by restricting to the comoving plane $z=0$, is a flat slicing of $dS_3$. Its extrinsic curvature
$K_{ab}$ is zero, so it solves the Nambu-Goto
equation~\cite{wallproc:GarrigaVilenkin1991}. In this case \(R_{nn}=3H^2\) and Eq.~\eqref{eq:rad-source} gives
\(S_\perp(\rho)=3H^2\rho \,q(\rho)\). "Ambient spacetime" curvature therefore sources the bulk axion modes even when $K_{ab}=0$. More details and an application to the collapse of a wall are discussed in Ref.~\cite{Favitta:WallSupplement}.

\section*{Acknowledgments}
The author is grateful to Pierre Sikivie, Roberto Passante, Lucia Rizzuto and Hyungjin Kim for valuable discussions and remarks.
This article is based on work from COST Action COSMIC WISPers (CA21106), supported by COST (European Cooperation in Science and Technology).
During the preparation of this manuscript, the author used generative artificial intelligence tools (ChatGPT 6.1, Claude Opus 5.5) to generate preliminary drafts of code and figures. The author has reviewed and edited the output, and takes full responsibility for the content of this publication.

\bibliographystyle{JHEP}
\bibliography{Axion_Domain_Wall_decoherence}

\end{document}